\documentclass[aps,prb,twocolumn,superscriptaddress,amsmath,amssymb,floatfix]{revtex4-2}
\usepackage[T1]{fontenc}
\usepackage[utf8]{inputenc}
\usepackage{lmodern}
\usepackage{bm}
\usepackage{graphicx}
\usepackage{placeins}
\usepackage{booktabs}

\graphicspath{{figs/}{./}}

\AtBeginDocument{%
  \setlength{\abovedisplayskip}{5pt plus 2pt minus 2pt}%
  \setlength{\belowdisplayskip}{5pt plus 2pt minus 2pt}%
  \setlength{\abovedisplayshortskip}{2pt plus 1pt minus 1pt}%
    \setlength{\belowdisplayshortskip}{3pt plus 1pt minus 1pt}%
  \setlength{\abovecaptionskip}{4pt}%
  \setlength{\belowcaptionskip}{0pt}%
}

\newcommand{\figfile}[2][\linewidth]{%
  \IfFileExists{figs/#2}{\includegraphics[width=#1]{#2}}{%
  \IfFileExists{#2}{\includegraphics[width=#1]{#2}}{%
  \fbox{\begin{minipage}[c][3.0cm][c]{0.88\linewidth}\centering\small
  figure file: \texttt{\detokenize{#2}}\end{minipage}}}}}

\newcommand{\kk}{\bm{k}}
\newcommand{\qq}{\bm{q}}
\newcommand{\ii}{\mathrm{i}}
\newcommand{\ee}{\mathrm{e}}
\newcommand{\diag}{\operatorname{diag}}
\newcommand{\sgn}{\operatorname{sgn}}

\usepackage{hyperref}
\hypersetup{colorlinks=true,linkcolor=blue,citecolor=red,urlcolor=magenta}

\begin{document}

\title{Enhanced spin-polarized photocurrent and topological phase transitions in a Floquet altermagnetic Lieb lattice}

\author{Wentao~Qiu}
\affiliation{National Laboratory of Solid State Microstructures and School of Physics,
Nanjing University, Nanjing 210093, China}
\author{R.~Shen}
\affiliation{National Laboratory of Solid State Microstructures and School of Physics,
Nanjing University, Nanjing 210093, China}
\affiliation{Collaborative Innovation Center of Advanced Microstructures,
Nanjing University, Nanjing 210093, China}
\email{shen@nju.edu.cn}

\date{December 10th, 2026}

\begin{abstract}
We study the topological phase
transitions of a $d$-wave four-band altermagnetic Lieb lattice under high-frequency Floquet driving. It is shown that a quantum spin Hall phase and a quantum anomalous Hall phase can be induced by the Floquet light. It is predicted that under an additional low-frequency light a spin-polarized third-order photocurrent will emerge, and can be significantly enhanced as the driving amplitude of the Floquet light approaches the topological phase transition boundary.   These results provide an all-optical method for controlling the topological phase and the spin polarization of the photocurrent in altermagnets.
\end{abstract}

\maketitle

\section{Introduction}

Collinear magnetic materials have long been classified as ferromagnets or
antiferromagnets according to their macroscopic magnetisation and their band
spin splitting.  A class of collinear magnets known as altermagnets has
recently broken this dichotomy \cite{smejkal2022a,smejkal2022b}.  In an
altermagnet, the net
magnetisation vanishes as in an antiferromagnet, while the bands in altermagnetic system acquire a
nonrelativistic, momentum-dependent spin splitting like in a ferromagnet
\cite{hayami2019,yuan2020,liu2022spin,mazin2021}.  The scale of the splitting can reach the
 order of eV, far beyond that of spin-orbit origin.  According
to the symmetry of the splitting in momentum space, altermagnets are
classified into $d$-wave, $g$-wave and $i$-wave types \cite{smejkal2022c}. 
Spin-split transport signals consistent with the altermagnetic order has been
 observed in MnTe\cite{krempasky2024} and Mn$_5$Si$_3$\cite{reichlova2024}. Altermagnetism has further been predicted in CrAs\cite{fakhredine2023},  perovskite oxides\cite{naka2021,naka2025,solovyev2025,bai2024review} and monolayers such as V$_2$O\cite{taskiran2026v2o} and CrO\cite{yang2025cro}.

Currently, transport
properties and responses to external field in altermagnets,  have been widely studied. Spin currents can emerge with electric fields and temperature
gradients in $d$-wave altermagnets \cite{naka2019}; topological phase
transitions can be controlled via strain in an altermagnet\cite{fu2025strain}; 
efficient spin-splitter based on altermagnetism have been proposed \cite{gonzalez2021}; the circular-dichroism responses in altermagnets has also been reported in an optical way \cite{ezawa2025bpv,ezawa2025pwave,ezawa2026third} and in an acoustic way \cite{li2026cpd}, respectively. An anisotropic
enhanced magnetoresistance \cite{smejkal2022gmr} is also proposed. These properties
make altermagnets an important platform for 
spintronics.

One of the most active tools of band engineering is Floquet driving.  Light
couples to the electrons of a solid , thus serves as a time-periodic electric field and generates quasienergy sidebands
known as Floquet states through multiphoton absorption and emission, in analogy with the Bloch states of a periodic
lattice \cite{gonzalezleon2013,wang2013}.  Strong  coupling can
change the symmetry of the material and thus engineer the energy band dynamically, including energy gap opening and band inversion that are
essential for nonequilibrium topology. Therefore,  Floquet engineering  acts as
a dynamical switch for tuning topological materials \cite{rudner2020}.   Theories and experiments have
accumulated a wealth of examples, including the observation of Floquet-Bloch
states on the surface of a topological insulator \cite{wang2013}, the
prediction and realisation of the light-induced anomalous Hall effect in
graphene \cite{oka2009,mciver2020}, the proposal of Floquet topological
insulators \cite{lindner2011,kitagawa2010}, the realisation of the Haldane
phase in artificial graphene \cite{jotzu2014}, and the discovery of anomalous
edge states in periodically driven systems \cite{rudner2013}.

Recent work on the four-band Lieb model has shown that the low-energy gap and topological phase transitions associated with it can be tuned by external force like strain \cite{fu2025strain,chen2026qsh,xie2026floquet}. In this work,  a high-frequency Floquet drive is applied on a $d$-wave four-band altermagnetic Lieb lattice. It is shown that a quantum spin Hall (QSH) phase and a quantum anomalous Hall (QAH) phase can be induced, which provides an all-optical topological phase control. The analytic formulas for the photoconductivity and the photocurrent are also given under the joint action of
a low-frequency elliptically polarised probe and the high-frequency drive, and one finds that a spin-polarised  photocurrent will appear under proper ellipticity angles and will be strongly enhanced as the drive amplitude approaches the topological
transition boundary.

\section{Model}

\begin{figure}[!t]
\centering
\includegraphics[width=0.8\linewidth]{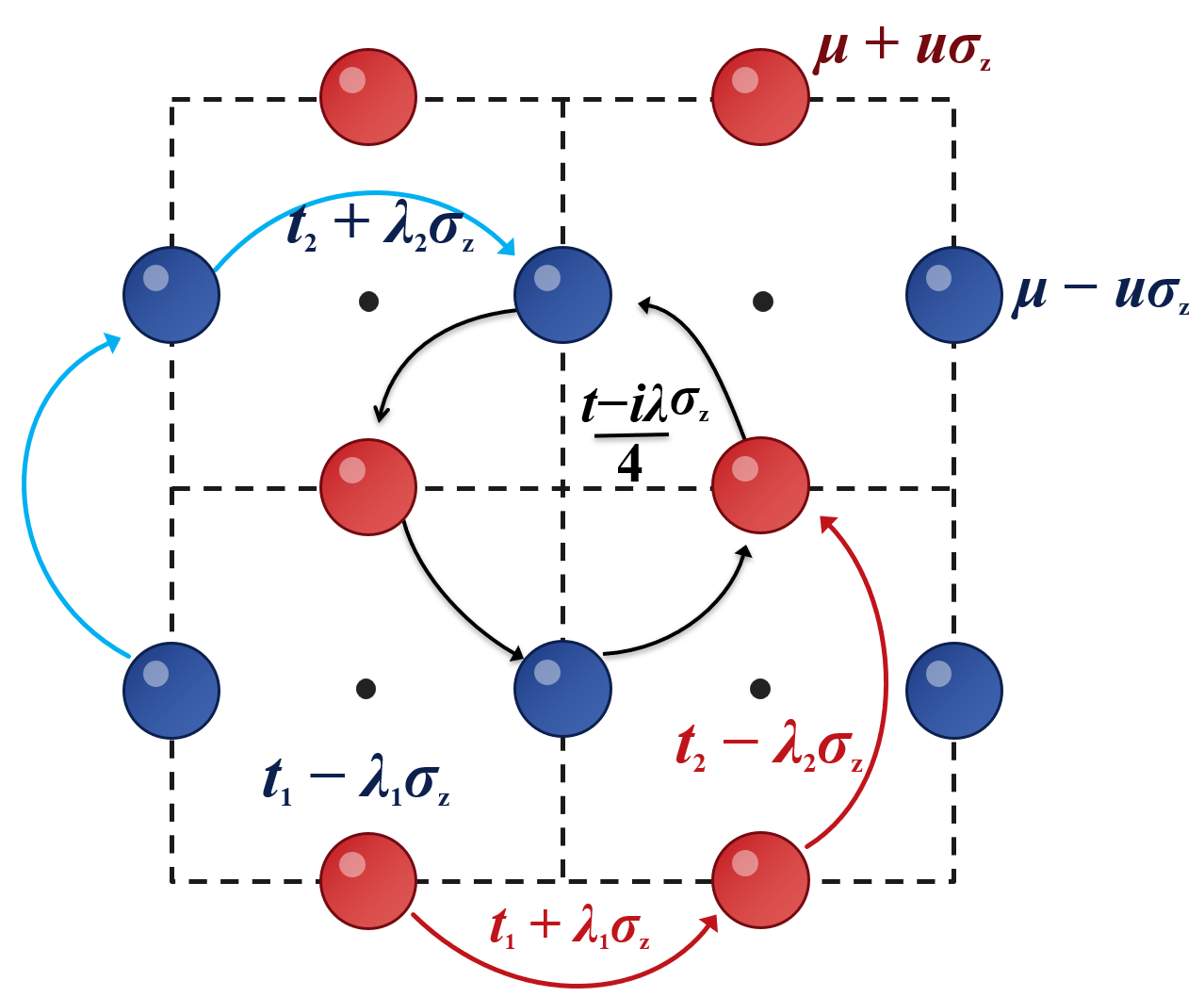}
\caption{Geometry of the four-band Lieb lattice.  $t$ and $\lambda$ are the
nearest-neighbour hopping and spin-orbit coupling, $t_1,t_2$ the
next-nearest-neighbour hoppings and $\lambda_1,\lambda_2$ the corresponding
spin-orbit couplings.  The tight-binding model is built from the red
(spin-up) and blue (spin-down) sites.  Red (blue) arrows mark
hoppings between neighbours of the same spin and black arrows label hoppings between
nearest neighbours of opposite spin. }
\label{fig:lattice}
\end{figure}

We adopt a four-band tight-binding Lieb model with $d$-wave altermagnetism as proposed in Ref.~\cite{fu2025strain}, with the lattice constant $a$, the reduced Planck
constant $ $ and the electron charge $e$ set to unity. The Hamiltonian of the system is written as

\begin{equation}
\label{eq:H}
\begin{aligned}
&H(\bm{k})={}A(\cos k_x+\cos k_y)\,\tau_0\sigma_0
\\&+B(\cos k_x-\cos k_y)\,\tau_z\sigma_0\\
&
+t\cos\tfrac{k_x}{2}\cos\tfrac{k_y}{2}\,\tau_x\sigma_0
+\lambda\sin\tfrac{k_x}{2}\sin\tfrac{k_y}{2}\,\tau_y\sigma_z\\&
+C(\cos k_x-\cos k_y)\,\tau_0\sigma_z\\&
+\left[u+D(\cos k_x+\cos k_y)\right]\tau_z\sigma_z,
\end{aligned}
\end{equation}
where $k_{x,y}$ is the momentum of the electron and $\sigma_i$ and $\tau_i$ are the Pauli matrices acting in the spin and the sublattice space, respectively. The schematic diagram of the hoppings in the lattice is illustrated in Fig.~\ref{fig:lattice}, where $t$, $t_1$, $t_2$ denote the hopping strengths, $\lambda$, $\lambda_1$, $\lambda_2$ represent the spin-orbit coupling, and $u$ represents the  local magnetic moment. $A=t_1+t_2$ and $B=t_1-t_2$ are defined to respectively describe the isotropic and anisotropic next-nearest-neighbour hoppings arising from the effective field of the nonmagnetic atoms.  $C=\lambda_1+\lambda_2$ and $D=\lambda_1-\lambda_2$ are similarly defined for the next-nearest-neighbour spin-orbit coupling. Since $H$ commutes with $\sigma_z$, the spin is a good quantum number and the Hamiltonian can split into blocks $H_s=\bm{h}\cdot\boldsymbol{\tau}$ labelled by $s=\pm1$. 

\begin{figure}[!t]
\centering
\includegraphics[width=0.6\linewidth]{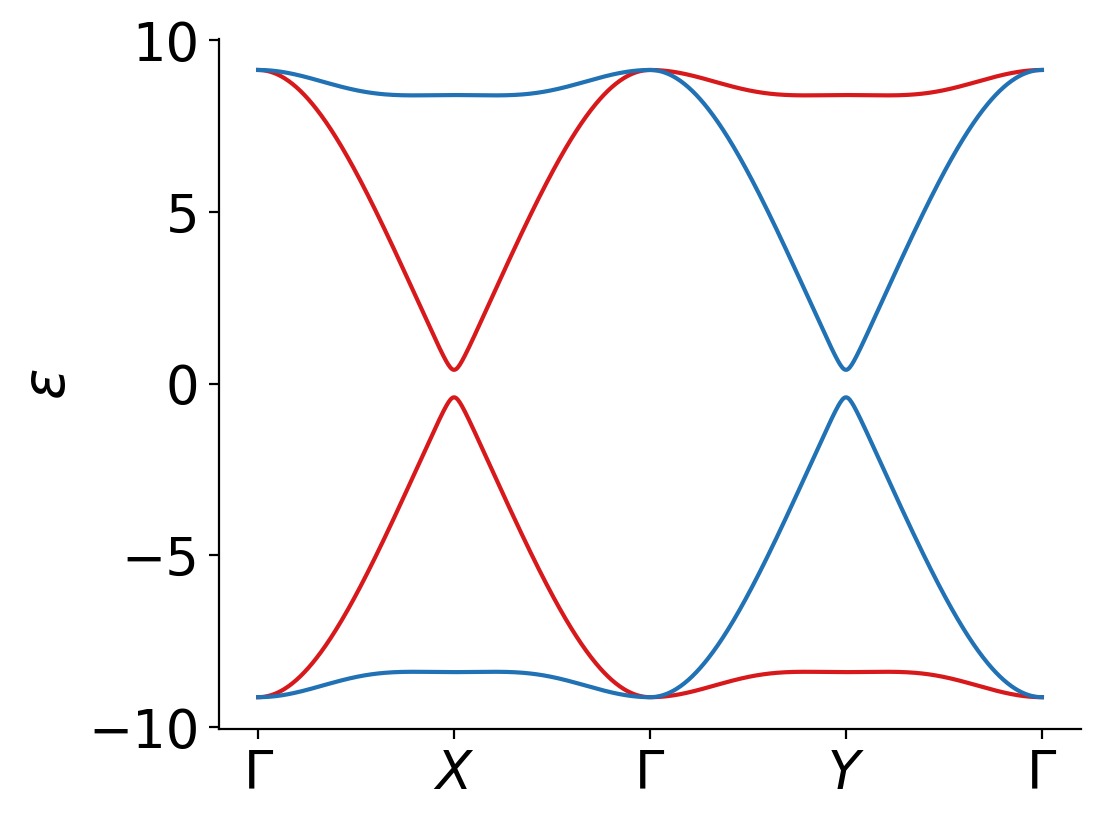}
\caption{Bands along $\Gamma$-$X$-$\Gamma$-$Y$-$\Gamma$.  The spectrum is spin
split, with the red curve for the spin-up bans and theblue curve for the spin-down bands, respectively. One observes  
the $C_{4z}\mathcal{T}$ symmetry as expected in an $d$-wave altermagnet and the
valley structure around $X$ and $Y$.}
\label{fig:bands}
\end{figure}

The bands obtained from Eq. (\ref{eq:H}) obey
the $C_{4z}\mathcal{T}$ symmetry combining with four-folded rotation and time resersal transformation, corresponding to the $d$-wave altermagnetism, as shown in Fig.~\ref{fig:bands}. The high-symmetry points of the Brillouin-zone edges, $\ X=(\pi,0)$ and $Y=(0,\pi)$, host
the two valleys. The low-energy gap of the spin-up channel is at $X$ and that of the
spin-down channel at $Y$.  
Expanding the Block Hamiltonian $H_{s}$ near $X$ as $\kk=(\pi+q_1,q_2)$ and
keeping terms linear in momentum gives
\begin{equation}
\label{eq:HX}
H_{X,s}=-tq_1\tau_x+s\lambda q_2\tau_y+M_s\tau_z ,
\end{equation}
with
\begin{equation}
\label{eq:M}
M_s=2us-4B .
\end{equation}
A similar expansion near $Y$ yields
\begin{equation}
\label{eq:HY}
H_{Y,s}=-tq_2\tau_x-s\lambda q_1\tau_y-M_s\tau_z .
\end{equation}
Given spin $s=\pm1$, both valleys can be written in the form of massive Dirac cones as $H_{i,s}=\bm{h}_{i,s}\cdot\boldsymbol\tau$, with
\begin{equation}
\label{eq:hi}
\bm{h}_{i,s}=(V_{i,s}\qq+M_{i,s}\hat{z}),
\end{equation}
where $\bm q$ denotes the momentum measured from the valley center, $V_{i,s}$ and $M_{i,s}$ play the role of the velocity matrix and the mass term, respectively, and the index $i=X,Y$ labels the valley while $s$ labels the spin. Explicitly,
\begin{equation}
\label{eq:V}
\begin{gathered}
V_{X,s}=\diag(-t,\ s\lambda),\qquad
V_{Y,s}=\begin{pmatrix}0&-t\\ -s\lambda&0\end{pmatrix},\\[4pt]
M_{X,s}=2su-4B,\qquad M_{Y,s}=-2su+4B=-M_{X,s}.
\end{gathered}
\end{equation}
For a given spin, the two valley masses are opposite. 
The quantum metric and the Berry curvature of the cone at the valley center $\bm q=0$ take the values
\begin{equation}
\label{eq:geom}
\begin{aligned}
g^{i,s}_{\mu\nu}(0)&=\frac{(V_{i,s}^{\mathrm T}V_{i,s})_{\mu\nu}}{4M_{i,s}^{2}},\\
\Omega^{i,s}_{12}(0)&=\frac{\sgn(M_{i,s})\det V_{i,s}}{2M_{i,s}^{2}},
\end{aligned}
\end{equation}
The combined symmetry
$C_{4z}\mathcal{T}$ connects the $X$ and $Y$ valleys, resulting in the opposite Berry curvatures of the two valleys in the global
coordinate frame,
so that the total Chern number vanishes.  Because the spin is a good quantum
number, one may nevertheless define a spin Chern number
\cite{feng2025typeII,yang2011qsh,sheng2006spinchern,sheng2013spinchernreview}
\begin{equation}
\label{eq:Cs}
C_s=\frac{C_\uparrow-C_\downarrow}{2}
=\frac{1}{4\pi}\int\left[\Omega_\uparrow-\Omega_\downarrow\right]\,d^2k ,
\end{equation}
where $C_\uparrow$ and $C_\downarrow$ are the Chern numbers of the spin-up and
spin-down channels, respectively.

The masses of spin-$s$ particle are
$2us-4B$ at the $X$ valley and $2us+4B$ at the $Y$ valley, respectively, both contributing
to the Chern number counting, so that
\begin{equation}
\label{eq:Cup}
\centering
\begin{aligned}
C_\uparrow=\tfrac{1}{2}\sgn(t\lambda)[\sgn(u+&2B)-\sgn(u-2B)],\\
C_s=-C_\downarrow&=C_\uparrow.
\end{aligned}
\end{equation}

Throughout this paper we focus on the cones whose gap can be closed, since the closing of this gap is what drives the topological transitions and determines the edge of optical absorption. Therefore, we only keep the index $i$ below, and denote $M_0=|2u-4B|,\ V_X=V_{X,\uparrow}$ and $V_Y=V_{Y,\downarrow}$. 

A probe field is induced to exicite the electrons from the valence band to the conduction band, taken as
$\bm{E}(\omega)=E(\bm{e}_x\cos\theta+\ii\bm{e}_y\sin\theta)$
with $\theta$ the ellipticity angle.  According to Fermi's golden rule, the squared
interband matrix element defines the weight
\begin{equation}
\label{eq:w}
\begin{aligned}
w^{(i)}(0;\theta)={}&g_{11}^{(i)}(0)\cos^{2}\theta
+g^{(i)}_{22}(0)\sin^{2}\theta\\
&+\Omega^{(i)}_{12}(0)\sin\theta\cos\theta ,
\end{aligned}
\end{equation}
in which the respective contributions to the transition probability  from quantum metric and the Berry curvature  are tuned by
the ellipticity.  The linear photoconductivity and its band-edge value are~\cite{ezawa2025bpv}
\begin{equation}
\label{eq:sigma}
\begin{aligned}
\sigma^{(i)}(\omega;\theta)&= \sigma_H\!\int\! w^{(i)}(\kk;\theta)\,
\delta(\varepsilon^{(i)}_{+-} - \omega)\,d^2k,\\
\sigma^{(i)}_{\rm edge}&=\frac{\pi \sigma_H|M_i|\,w^{(i)}(0;\theta)}{|\det V_i|},
\end{aligned}
\end{equation}
with $\sigma_H=e^{2}/\hbar =1$, $\varepsilon^{(i)}_{+-}=2|\bm h_i|$ and the band-edge value following from the limit of
the transition-shell integral.  In the four-band altermagnet on the Lieb
lattice, the spatial inversion symmetry is preserved, which forbids the
injection and shift currents and hence all second-order nonlinear
photocurrents.  The leading response is the third-order(or jerk) current,
which originates from the derivative of the velocity difference of the
excited carriers~\cite{ezawa2025pwave},
\begin{equation}
\label{eq:J}
\begin{aligned}
J^{(i)}(\omega;\theta)&=N\!\int\! w^{(i)}(\kk;\theta)\,
\frac{\partial^{2}\varepsilon^{(i)}_{+-}}{\partial k^{2}}\,
\delta(\varepsilon^{(i)}_{+-}- \omega)\,d^2k,\\
J^{(i)}_{\rm edge}&=\frac{2\pi N\,w^{(i)}(0;\theta)}{|\det V_i|}\,
\frac{\partial^{2}\varepsilon_{+-}^{(i)}}{\partial k^{2}}\Big|_{\bm q=0},
\end{aligned}
\end{equation}
\begin{equation}
\label{eq:N3}
N=\frac{1}{[\omega^2+(1/\tau)^{2}]^2}\cdot\frac{4\pi }{ V}\,
|E(\omega)|^2E_{\rm ext}(0),
\end{equation}
where $\omega$ is the probe frequency, $\tau$ the relaxation time and
$E_{\rm ext}(0)$ a static extraction field.  A vanishing weight means complete
absence of absorption, which we call extinction in the following context.  Extinction requires the discriminant$(\Omega_{12}^{(i)})^2-4g_{11}^{(i)}g_{22}^{(i)}
=-(V_{xx}V_{yx}+V_{xy}V_{yy})^2/4M^4\geq 0$, equivalent to the orthogonality between the two columns of the velocity matrix $V$. In this case, the weight
becomes a perfect square and the dark angles are
\begin{equation}
\label{eq:dark0}
\tan\theta_X=\sgn(M_X)\,t/\lambda,\qquad
\tan\theta_Y=\sgn(M_Y)\,\lambda/t .
\end{equation}
The two dark angles have opposite signs, so that switching the probe ellipticity
exchanges the excited spin.

We now introduce a high-frequency elliptically polarised drive.  When the
drive frequency exceeds the full bandwidth $W$, the drive only induces virtual
processes without real absorption, and a high-frequency expansion of the
periodic evolution operator applies \cite{bukov2015,abanin2015}.  The vector potential and the complex
polarisation vector of the drive are
\begin{equation}
\label{eq:At}
\begin{aligned}
\bm{A}(t)&=\mathcal A(\cos\xi\cos\Omega t,\;\sin\xi\sin\Omega t),\\
\bm{p}&=(\cos\xi,\;\ii\sin\xi),
\end{aligned}
\end{equation}
where $\xi$ is the drive ellipticity and $\Omega$ the drive frequency.  For
$\Omega\gg W$,  the Peierls substitution \cite{bukov2015} attaches the
phase $\exp[\ii\bm{A}\cdot\bm{d}]$ to the hopping matrix element of the bond
$\bm{d}$, so that the bond phase reads
$\theta_d(t)=\mathcal A\,\mathrm{Re}[(\bm{d}\cdot\bm{p})\ee^{\ii\Omega t}]$.
The Jacobi--Anger expansion
\begin{equation}
\label{eq:JA}
\ee^{\ii z\cos\Omega t}=\sum_{n}\ii^{n}J_n(z)\,\ee^{\ii n\Omega t}
\end{equation}
together with the Magnus expansion of the periodic evolution operator
\cite{blanes2009,mikami2016}
\begin{equation}
\label{eq:magnus}
\begin{aligned}
H_{\rm eff}=H^{(0)}+\sum_{n\ge1}\frac{[H^{(n)},H^{(-n)}]}{n\Omega}\\
+\sum_{n\neq0}\frac{[H^{(0)},H^{(n)}]}{n\Omega}
+\mathcal{O}(\Omega^{-2}),
\end{aligned}
\end{equation}
allows the effective Hamiltonian to be constructed order by order.  At
sufficiently high frequency, only the
$n=0$ harmonic of each bond phase is retained, which amounts to multiplying every bond
hopping by a Bessel factor \cite{eckardt2017},
\begin{equation}
\label{eq:bessel}
T_d\to T_d\,J_0\!\left(\mathcal A\,|\bm{d}\cdot\bm{p}|\right).
\end{equation}
A practical bound
is set by the first zero of the Bessel function, below which the dressed hoppings vary monotonically
and heating become appreciable \cite{abanin2015}.
The four diagonal nearest-neighbour bonds have identical projections $\mathcal A/2$, and are all multiplied by $J_0(\mathcal A/2)$ independently of the ellipticity,
while the two axial next-nearest-neighbour bonds are multiplied by $J_0(\mathcal A\cos\xi)$ and
$J_0(\mathcal A\sin\xi)$, respectively.  The zeroth-order valley parameters are therefore
\begin{equation}
\label{eq:M0}
\begin{aligned}
&V_i\to J_0(\mathcal A/2)\,V_i,\qquad M_Y(\mathcal A)=-M_X(\mathcal A),\\
&M_X(\mathcal A)=M(\mathcal A)=2u-2B\,S(\mathcal A,\xi),\\
&S(\mathcal A,\xi)=J_0(\mathcal A\cos\xi)+J_0(\mathcal A\sin\xi).
\end{aligned}
\end{equation}
The two valley masses remain opposite, the velocity matrix is scaled as a
whole, and the gaps are now continuously tunable with the drive amplitude.

The first-order correction originates from the
first commutator of the drive Hamiltonian in momentum space. This correction is valid for drive frequencies below the
scale that separates the nonmagnetic sites of the parent Lieb lattice. Calculation at the
two valleys gives the mass correction
\begin{equation}
\label{eq:M1}
\begin{aligned}
&\delta M=\frac{8t\lambda J_1^2(\mathcal A/2)\sin2\xi}{\Omega},\\
&M_X\to M_X+\delta M,\qquad M_Y\to-M_X+\delta M .
\end{aligned}
\end{equation}
Now the two valley masses are no longer opposite, $C_{4z}\mathcal T$ symmetry is
broken, and the gaps of the two spins split.

\section{Results}
The topology property of the system is indicated by the energy gap. Without Floquet drive, the cones with the smaller gap $2|2u-4B|$ are those at $(X,\uparrow)$ and $(Y,\downarrow)$, and their masses are opposite. The cones at $(X,\downarrow)$ and $(Y,\uparrow)$ carry the larger gap $2|2u+4B|$.  For $|u/B|<2$ the two sign functions differ and $C_\uparrow=\pm1$, so the
system is a time-reversal-symmetry-broken quantum spin Hall (TRSB-QSH) state; for $|u/B|>2$ they
coincide, $C_\uparrow=0$, and the system is a trivial insulator.  The boundary
lies at $|u/B|=2$, where the gap closes.

\begin{figure}[!t]
\centering
\includegraphics[width=\linewidth]{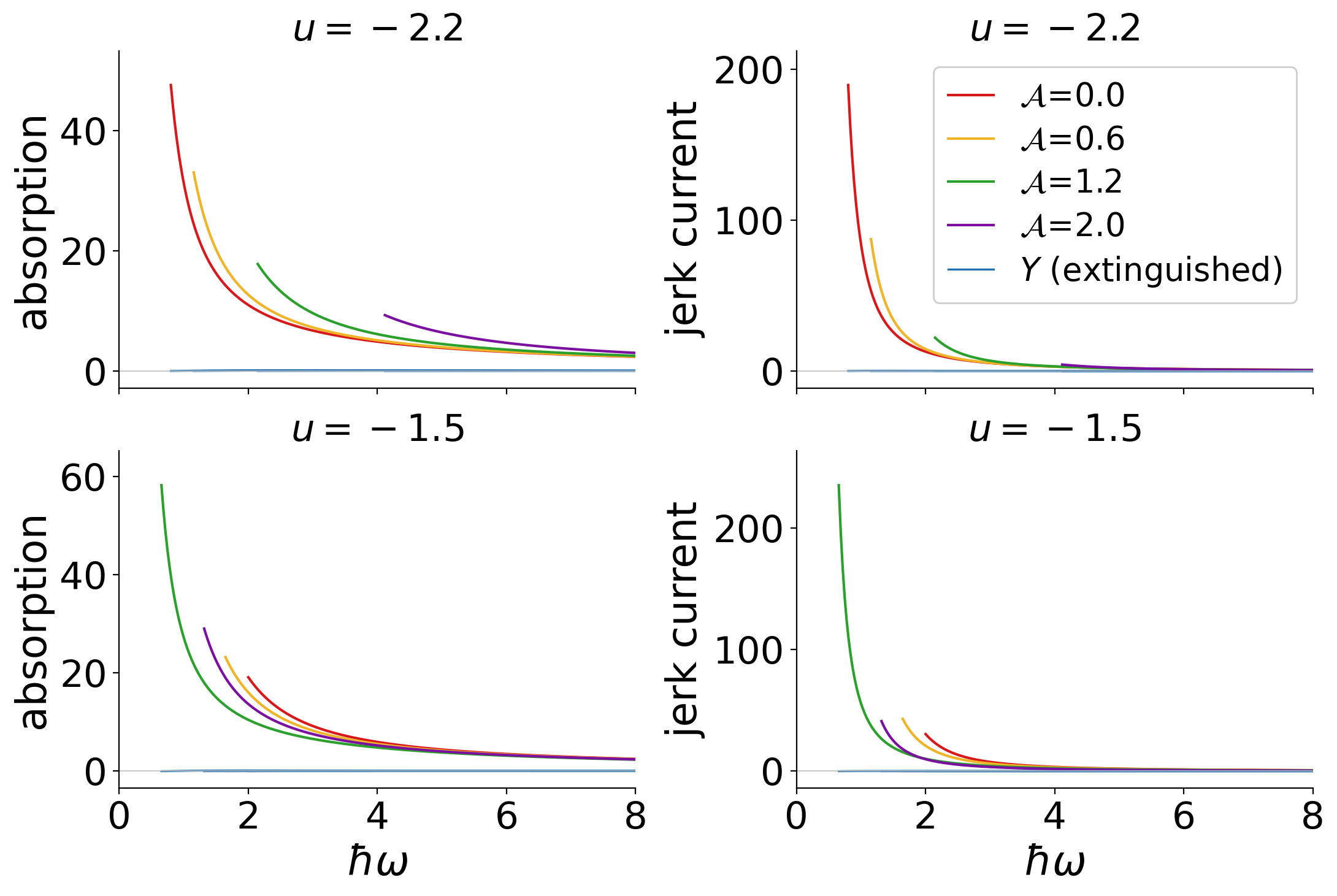}
\caption{Zeroth-order optical absorption (left) and third-order photocurrent (right) versus probe frequency $\omega$, at the $Y$-valley extinction angle, under elliptic drive $\xi=22.5^\circ$. The band edge shifts to higher (lower) frequency for $u/B>2$ ($u/B<2$); the purple curve turns back because $\mathcal{A}=2.0$ lies past the gap closing, where the edge reopens on the other side.}
\label{fig:order0}
\end{figure}

The Floquet driven does provide a route to control the gap. We first analyse the zeroth order approximation if the frequency is high enough.  Due to Eq.~(\ref{eq:M0}), the orthogonality of the two columns
of the velocity matrix is preserved under an overall scaling and the ratio
$\lambda/t$ is unchanged, so the dark angle is strictly independent of the
drive amplitude,
\begin{equation}
\label{eq:darkA}
\tan\theta_X(\mathcal A)=\tan\theta_X(0),\ \tan\theta_Y(\mathcal A)=\tan\theta_Y(0).
\end{equation}
Hence, to zeroth order, the mechanism by which the probe ellipticity selects a
spin is unaffected by the drive strength.  Instead, the band-edge strength
does change.  Substituting the zeroth-order parameters into
Eqs.~\eqref{eq:sigma} and~\eqref{eq:J} gives the scaling of the band-edge
photoconductivity and third-order photocurrent,
\begin{equation}
\label{eq:scaling}
\begin{aligned}
\frac{\sigma_{\rm edge}^{(i)}(\mathcal A)}{\sigma_{\rm edge}^{(i)}(0)}=\frac{|M(0)|}{|M(\mathcal A)|},
\frac{J_{\rm edge}^{(i)}(\mathcal A)}{J_{\rm edge}^{(i)}(0)}=J_0^2(\mathcal A/2)\,
\frac{|M(0)|^{2}}{|M(\mathcal A)|^{2}},
\end{aligned}
\end{equation}
where $M(\mathcal A)$ varies continuously with $\mathcal A$.  When $|M(\mathcal A)|$ grows with $\mathcal A$, the
band edge moves to higher frequency and the response decreases as $1/|M(\mathcal A)|$ or
$1/|M(\mathcal A)|^{2}$. When $|M(\mathcal A)|$ first decreases to zero and then grows, the band edge
first moves to lower frequency, the response is enhanced, diverging at the
closing point and then falls back.  The monotonicity of $|M(\mathcal A)|$ depends on the
material ratio $u/B$.  The photoconductivity and
the third-order photocurrent against probe frequency are shown in  Fig.~\ref{fig:order0}, for parameters at some Y-dark angle.  The band edge moves in opposite directions for the two values of $u/B$, and the response is strongly enhanced as the gap closes, as follows from the scaling relation Eq.~(\ref{eq:scaling}).
Under both parameter sets in Fig.~\ref{fig:order0}, the dark angle does not move and the perfect spin
selectivity survives. 

The mathematical divergence of the band-edge response as $M(\mathcal A)\to0$ is the standard behavior of a van Hove singularity: the joint density of states at the band edge of a gapless semiconductor diverges because the transition shell shrinks to a point. The same feature appears in the optical conductivity spectra of graphene and other Dirac materials\cite{gusynin2006}. Nevertheless, this divergence will be cut off in any real samples. For instance, finite relaxation time $\tau$ and temperature $T$ broaden the transition edge, so that the peak saturates once $|M(\mathcal A)|$ falls below $\max( 1/\tau,\,k_BT)$, and the perturbative expansion in the probe field breaks down when the third-order response becomes comparable to the linear one. Exactly at the band closing, the system is metallic and the insulating formulas no longer apply. The $1/|M(\mathcal A)|$ and $1/|M(\mathcal A)|^2$ are therefore interpreted as the enhancement mechanism valid up to the crossover region, rather than as unbounded growth.

\begin{figure}[!b]
\centering
\includegraphics[width=0.75\linewidth]{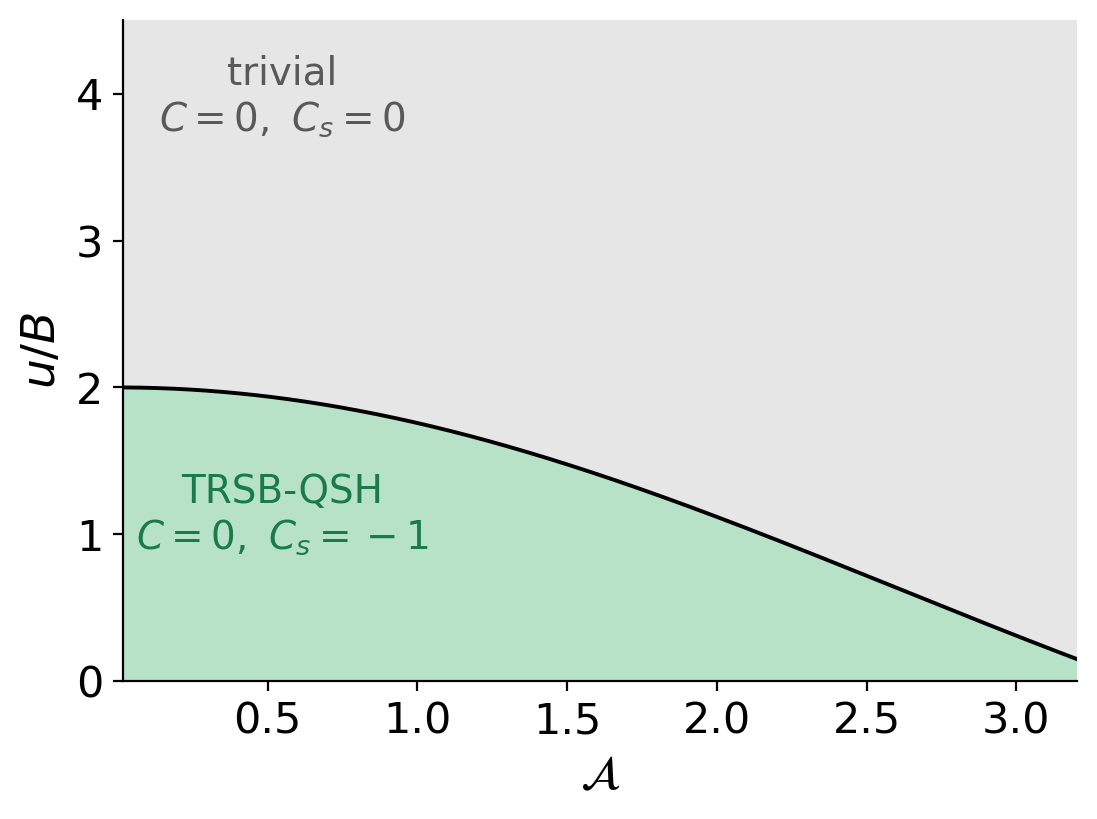}
\caption{Zeroth-order phase diagram.  The horizontal axis is the drive
amplitude $\mathcal A$ and the vertical axis the material ratio $u/B$, for drive
ellipticity $\xi=45^\circ$.}
\label{fig:phase0}
\end{figure}

To zeroth order, the combined $C_{4z}\mathcal{T}$ symmetry is unbroken, so the two
valley masses remain opposite and the total Chern number vanishes.  The phase
diagram is then classified by the spin Chern number, with boundaries given by
the gap-closing lines $u/B=S(\mathcal A,\xi)$.  The
zeroth-order phase diagram at $\xi=45^\circ$ is shown in  Fig.~\ref{fig:phase0}. The black curve is the phase boundary
$u/B=S(\mathcal A,\xi)$, i.e.\ the gap-closing line.  The green area represents the
TRSB-QSH state and the grey one represents the trivial insulator, respectively.

The first-order correction involves virtual photon processes and is inversely
proportional to the drive frequency $\Omega$. The commutator
$[H^{(1)},H^{(-1)}]$ is proportional to the directed area enclosed by the
vector potential in Eq.~(\ref{eq:At}), with the winding direction set by the
sign of $\xi$. The winding direction is reversed under time reversal operation, so that the sign of the correction is
changed and the symmetry $C_{4z}\mathcal{T}$ is broken. The dark angle and the band-edge scaling can also be obtained
analytically.  The corrected valley masses are now $M_X=M+\delta M$ and
$M_Y=-M+\delta M$, and the dark angles become
\begin{equation}
\label{eq:dark1}
\begin{aligned}
\tan\theta_X&=\sgn(M+\delta M)\frac{|v_x|}{|v_y|},\\
\tan\theta_Y&=\sgn(-M+\delta M)\frac{|v_y|}{|v_x|},
\end{aligned}
\end{equation}
with $|v_x|=tJ_0(\mathcal A/2)+(\mathcal A^{2}B\lambda/\Omega)\sin2\xi$ and
$|v_y|=\lambda J_0(\mathcal A/2)-(\mathcal A^{2}Bt/\Omega)\sin2\xi$.  Compared with that in the zeroth
order, the extinction phenomenon survives but the corresponding dark angle acquires a small shift of order
$\mathcal{O}(\mathcal A^{2}/\Omega)$ and the sign of the dark angle will change once $M\pm\delta M$ changes sign.  The band-edges corresponding to the two valleys are
\begin{equation}
\label{eq:edge1}
\begin{aligned}
\sigma_{\rm edge}^{X}(\mathcal A)&\propto\frac{1}{|M(\mathcal A)+\delta M(\mathcal A,\xi)|},\\
\sigma_{\rm edge}^{Y}(\mathcal A)&\propto\frac{1}{|-M(\mathcal A)+\delta M(\mathcal A,\xi)|}.
\end{aligned}
\end{equation}
As follows from the scaling relation Eq.~(\ref{eq:edge1}), for certain $\mathcal A$ and $\xi$, the mass of one of the valley will decrease
while that of the other increases, so that the response of the former is strongly
enhanced while that of the latter suppressed.

\begin{figure}[!t]
\centering
\includegraphics[width=1.0\linewidth]{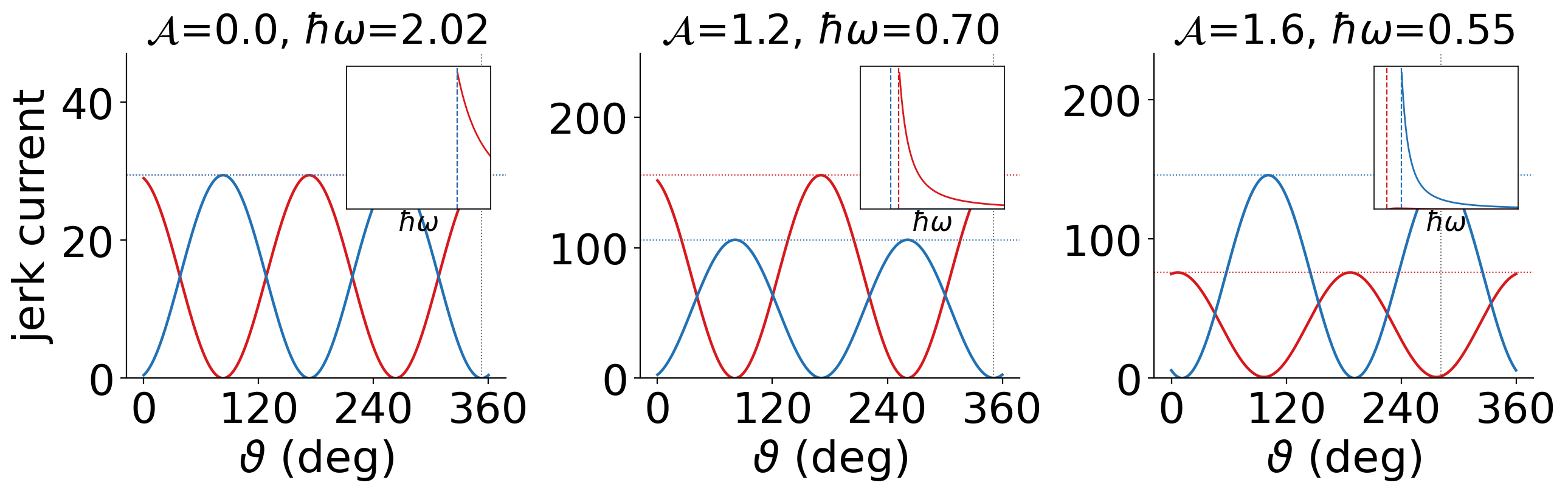}
\caption{Jerk current versus probe ellipticity at fixed probe frequency $\omega$ (main panels) and versus $\omega$ at a chosen extinction angle (insets). $u=-1.5$, $\xi=45^\circ$, $\Omega=40$. Red (blue) refers to the $X$ ($Y$) valley; dashed lines in the insets mark the two band edges. In each inset the probe is set to the extinction angle of one valley (blue curve for $\mathcal{A}=0,\,1.2$, and red curve for $\mathcal{A}=1.6$, respectively)}
\label{fig:order1}
\end{figure}

The response at first order under the elliptical
drive is shown in  Fig.~\ref{fig:order1}. In the main panels, the frequency is set above the higher band edge, and the horizontal dotted lines mark the peak of each curve. At $\mathcal{A}=1.6$ the drive has carried both valleys past their gap closing points, and the stronger response transfers from $X$ to $Y$. The band edges of the two spins split by an amount proportional to
$\delta M$.  As the drive amplitude approaches the closing point of one spin,
the response of that spin grows sharply while the other stays low, which
offers a way of selectively enhancing the jerk current of one spin channel through the drive
amplitude. 

\begin{figure}[!t]
\centering
\includegraphics[width=\linewidth]{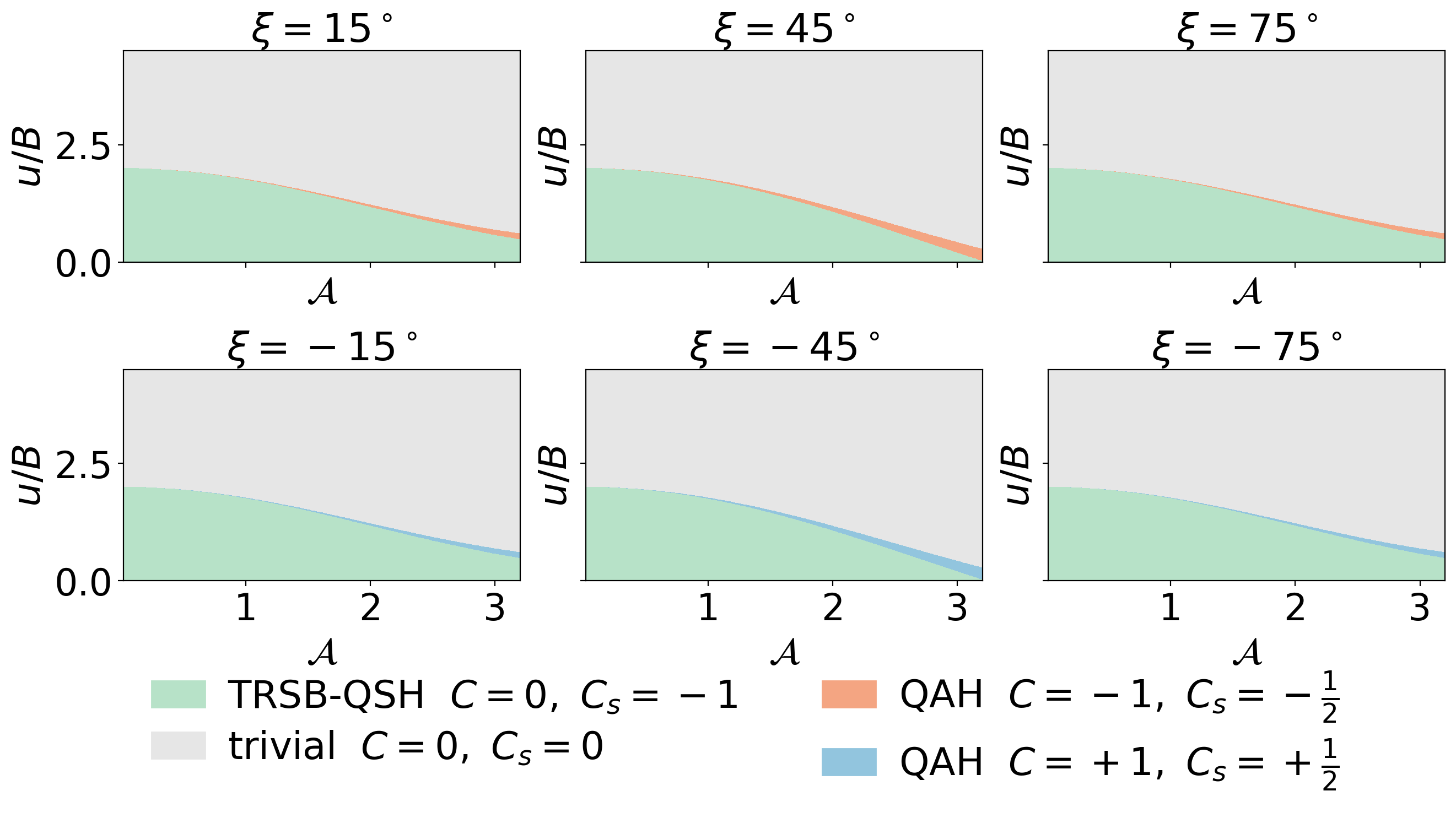}
\caption{First-order phase diagram.  The horizontal axis is the drive
amplitude $\mathcal A$, the vertical axis the material ratio $u/B$, and $\Omega=40$.
The six panels correspond to $\xi=\pm15^\circ$, $\pm45^\circ$ and $\pm75^\circ$.
}
\label{fig:phase1}
\end{figure}

The first-order correction also enriches the phase diagram, as shown in Fig.~\ref{fig:phase1}. Green presents the TRSB-QSH state is plotted as the green area, the
two chiralities of the QAH phase with opposite spin Chern
number are plotted as the orange and blue area, respectively, and the trivial insulator is plotted as the grey area.  The upper and lower rows are chiral
mirror images of each other. The masses of the two valleys are no
longer opposite, so that each spin undergoes its own topological transition and the
total Chern number no longer vanishes.  Between the respective closing points
of the two spins, a QAH window of finite width appears, in
which one spin channel is topologically nontrivial and the other trivial, which means
the total Chern number is quantised to $\pm1$.  The width of the window is
proportional to $\delta M$, which depends on the drive amplitude and frequency.  In Eq.~\eqref{eq:M1}, one finds that the sign of $\delta M$
is determined by $\sin2\xi$. Thus the sign of the drive ellipticity selects which
spin undergoes the transition first, and hence selects the chirality of the QAH phase.  This chirality selection arises, because the helicity of the complex polarization vector determines how the elliptical drive breaks the combined $C_{4z}\mathcal T$ symmetry. The transformation $\xi\to-\xi$ reverses the helicity and therefore induces a QAH phase of the opposite chirality.

\begin{figure}[!b]
\centering
\includegraphics[width=0.82\linewidth]{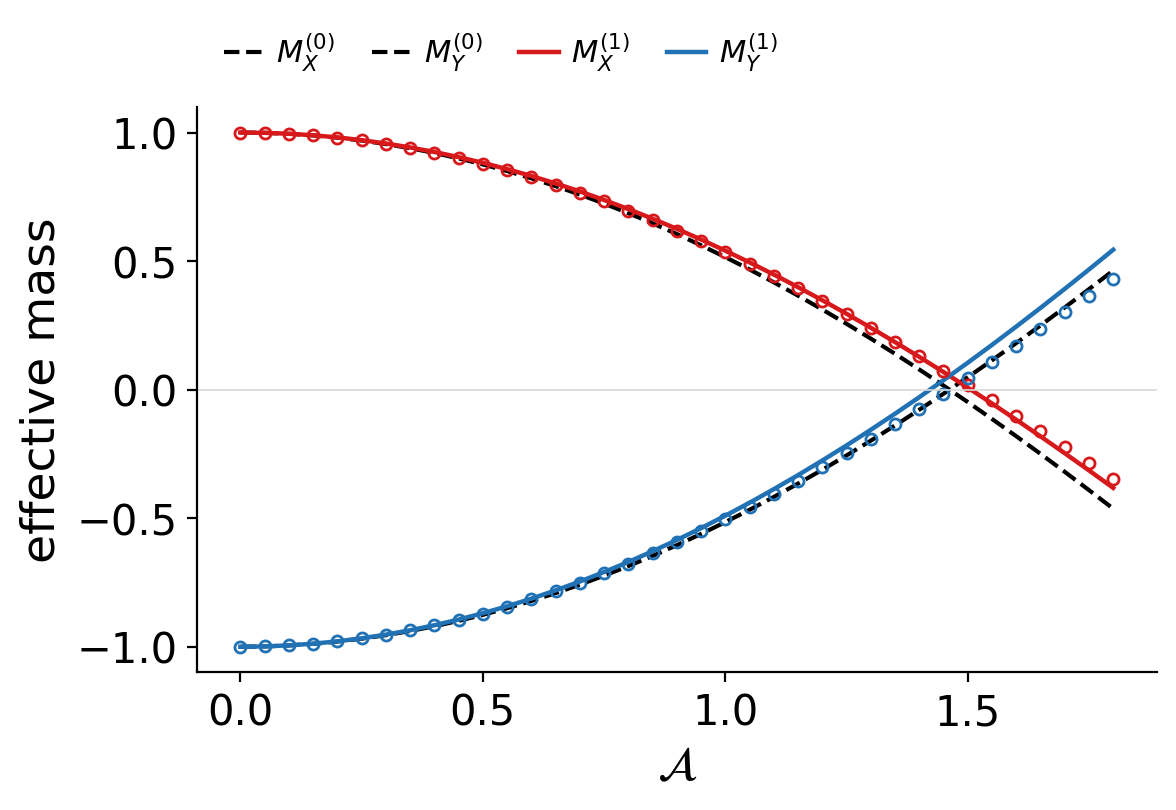}
\caption{Valley masses versus drive amplitude for $u=-1.5$ and $\xi=45^\circ$.
The black dashed lines are calculated from the zeroth order, red and blue solid lines are calculated from the first
order, and circles are calculated from the exact Floquet diagonalization result at $\Omega=40$.}
\label{fig:mass}
\end{figure}
Finally, we compare our results from the zeroth order approximation and the first order approximation with the results obtained from the exact 
diagonalisation of the Hamiltonian \cite{sambe1973}.  The dependence of the valley masses on the drive
amplitude is shown in Fig.~\ref{fig:mass}.  One finds that the first-order result agrees well with the exact one in 
the whole range of amplitudes, with the remaining error being of order
$1/\Omega^{2}$.  The higher-order corrections are therefore small and only
shift the phase boundaries slightly. The qualitative structure of the
phase diagrams is unaffected.

\FloatBarrier

\section{Summary}

We have studied the response and the topological phase
transitions of a $d$-wave altermagnetic Lieb lattice, under a high-frequency Floquet
field.  The low-energy effective theory is derived from the four-band tight-binding model, and the
photoconductivity and the third-order photocurrent under an elliptically
polarised probe are obtained analytically.

With the high-frequency drive present, the hoppings are renormalised at zeroth order, and the gaps become continuously tunable with the
drive amplitude.  The dark
angle is strictly independent of the amplitude, and the band-edge response is
scaled by $1/|M(\mathcal A)|$ and $1/|M(\mathcal A)|^{2}$.  Across the gap closing point, the system undergoes
a topological transition classified by the spin Chern number, switching
between the TRSB-QSH state and the trivial
insulator.  Considering the first order correction,  the combined $C_{4z}\mathcal{T}$ symmetry
will be broken and the gaps of the two spins split. A strong spin-selective enhancement of the response appears as the drive amplitude tends to close the gap of certain spin channel. Besides, a window of QAH phase
with quantised total Chern number opens between the two spin-resolved gap closing
points. The chirality of this phase is selected by the sign of the drive ellipticity
$\xi$.  Our
results may provide a basis for all-optically
controlled altermagnet-based spintronic devices.

\begin{acknowledgments}
This work is supported by the National Key R \& D Program of China (Grant No. 2022YFA1403601).
\end{acknowledgments}


\begin{thebibliography}{99}

\bibitem{smejkal2022a}
L.~\v{S}mejkal, J.~Sinova, and T.~Jungwirth,
\emph{Beyond conventional ferromagnetism and antiferromagnetism: A phase with
nonrelativistic spin and crystal rotation symmetry},
Phys.\ Rev.\ X \textbf{12}, 031042 (2022).
\href{https://doi.org/10.1103/PhysRevX.12.031042}{doi:10.1103/PhysRevX.12.031042}

\bibitem{smejkal2022b}
L.~\v{S}mejkal, J.~Sinova, and T.~Jungwirth,
\emph{Emerging research landscape of altermagnetism},
Phys.\ Rev.\ X \textbf{12}, 040501 (2022).
\href{https://doi.org/10.1103/PhysRevX.12.040501}{doi:10.1103/PhysRevX.12.040501}

\bibitem{hayami2019}
S.~Hayami, Y.~Yanagi, and H.~Kusunose,
\emph{Momentum-dependent spin splitting by collinear antiferromagnetic
ordering},
J.\ Phys.\ Soc.\ Jpn.\ \textbf{88}, 123702 (2019).
\href{https://doi.org/10.7576/JPSJ.88.123702}{doi:10.7576/JPSJ.88.123702}

\bibitem{yuan2020}
L.-D.~Yuan, Z.~Wang, J.-W.~Luo, E.~I.~Rashba, and A.~Zunger,
\emph{Giant momentum-dependent spin splitting in centrosymmetric low-$Z$
antiferromagnets},
Phys.\ Rev.\ B \textbf{102}, 014422 (2020).
\href{https://doi.org/10.1103/PhysRevB.102.014422}{doi:10.1103/PhysRevB.102.014422}

\bibitem{liu2022spin}
P.~Liu, J.~Li, J.~Han, X.~Wan, and Q.~Liu,
\emph{Spin-group symmetry in magnetic materials with negligible spin-orbit
coupling},
Phys.\ Rev.\ X \textbf{12}, 021016 (2022).
\href{https://doi.org/10.1103/PhysRevX.12.021016}{doi:10.1103/PhysRevX.12.021016}

\bibitem{mazin2021}
I.~I.~Mazin, K.~Koepernik, J.~D.~Johannes, R.~Gonz\'alez-Hern\'andez, and
L.~\v{S}mejkal,
\emph{Prediction of unconventional magnetism in doped FeSb$_2$},
Proc.\ Natl.\ Acad.\ Sci.\ USA \textbf{118}, e2108924118 (2021).
\href{https://doi.org/10.1073/pnas.2108924118}{doi:10.1073/pnas.2108924118}

\bibitem{smejkal2022c}
L.~\v{S}mejkal, J.~Sinova, and T.~Jungwirth,
\emph{Altermagnetism: spin-momentum locked phase protected by non-relativistic
symmetries},
arXiv:2105.05820.
\href{https://arxiv.org/abs/2105.05820}{arXiv:2105.05820}

\bibitem{krempasky2024}
J.~Krempask\'y, L.~\v{S}mejkal, S.~W.~D'Souza, M.~Hajlaoui, G.~Springholz,
K.~Uhl\'i\v{r}ov\'a, F.~Alarab, P.~A.~C.~Constantinou, V.~Strocov,
D.~Usanov \emph{et al.},
\emph{Altermagnetic lifting of Kramers spin degeneracy},
Nature \textbf{626}, 517 (2024).
\href{https://doi.org/10.1038/s41586-023-06907-7}{doi:10.1038/s41586-023-06907-7}

\bibitem{reichlova2024}
H.~Reichlov\'a, R.~Lopes Seeger, R.~Gonz\'alez-Hern\'andez, I.~Kounta,
R.~Schlitz, D.~Kriegner, P.~Ritzinger, M.~Lammel, M.~Leivisk\"a,
A.~Birk Hellenes \emph{et al.},
\emph{Observation of a spontaneous anomalous Hall response in the Mn$_5$Si$_3$
$d$-wave altermagnet candidate},
Nat.\ Commun.\ \textbf{15}, 4961 (2024).
\href{https://doi.org/10.1038/s41467-024-48493-w}{doi:10.1038/s41467-024-48493-w}

\bibitem{fakhredine2023}
A.~Fakhredine, R.~M.~Sattigeri, G.~Cuono, and C.~Autieri,
\emph{Interplay between altermagnetism and nonsymmorphic symmetries generating
large anomalous Hall conductivity by semi-Dirac points induced anticrossings},
Phys.\ Rev.\ B \textbf{108}, 115138 (2023).
\href{https://doi.org/10.1103/PhysRevB.108.115138}{doi:10.1103/PhysRevB.108.115138}

\bibitem{naka2021}
M.~Naka, Y.~Motome, and H.~Seo,
\emph{Perovskite as a spin current generator},
Phys.\ Rev.\ B \textbf{103}, 125114 (2021).
\href{https://doi.org/10.1103/PhysRevB.103.125114}{doi:10.1103/PhysRevB.103.125114}

\bibitem{naka2025}
M.~Naka, Y.~Motome, and H.~Seo,
\emph{Altermagnetic perovskites},
npj Spintronics \textbf{3}, 1 (2025).
\href{https://doi.org/10.1038/s44306-024-00066-9}{doi:10.1038/s44306-024-00066-9}

\bibitem{solovyev2025}
I.~V.~Solovyev, S.~A.~Nikolaev, and A.~Tanaka,
\emph{Altermagnetism and weak ferromagnetism},
npj Quantum Mater.\ \textbf{11}, 54 (2026).
\href{https://doi.org/10.1038/s41535-026-00900-9}{doi:10.1038/s41535-026-00900-9}

\bibitem{bai2024review}
L.~Bai, W.~Feng, S.~Liu, L.~\v{S}mejkal, Y.~Mokrousov, and Y.~Yao,
\emph{Altermagnetism: Exploring new frontiers in magnetism and spintronics},
Adv.\ Funct.\ Mater.\ \textbf{34}, 2409327 (2024).
\href{https://doi.org/10.1002/adfm.202409327}{doi:10.1002/adfm.202409327}

\bibitem{taskiran2026v2o}
T.~Ta\c{s}k{\i}ran, S.~Ershadrad, B.~Sanyal, and C.~\c{S}ahin,
\emph{Novel 2D altermagnetic vanadium oxide with a buckled Lieb structure},
arXiv:2606.08637.
\href{https://arxiv.org/abs/2606.08637}{arXiv:2606.08637}

\bibitem{yang2025cro}
N.-J.~Yang, Z.~Huang, and J.-M.~Zhang,
\emph{Spin-selective second-order topological insulators enabling
cornertronics in two-dimensional altermagnets},
Nano Lett.\ \textbf{25}, 15495 (2025).
\href{https://doi.org/10.1021/acs.nanolett.5c03191}{doi:10.1021/acs.nanolett.5c03191}

\bibitem{naka2019}
M.~Naka, S.~Hayami, H.~Kusunose, Y.~Yanagi, Y.~Motome, and H.~Seo,
\emph{Spin current generation in organic antiferromagnets},
Nat.\ Commun.\ \textbf{10}, 4305 (2019).
\href{https://doi.org/10.1038/s41467-019-12229-y}{doi:10.1038/s41467-019-12229-y}

\bibitem{fu2025strain}
Z.~Fu, M.~Hu, A.~Li, H.~Duan, J.~Liu, and F.~Ouyang,
\emph{Multiple topological phases controlled via strain in two-dimensional
altermagnets},
arXiv:2507.22474.
\href{https://arxiv.org/abs/2507.22474}{arXiv:2507.22474}

\bibitem{gonzalez2021}
R.~Gonz\'alez-Hern\'andez, L.~\v{S}mejkal, K.~V\'yborn\'y, Y.~Yahagi,
J.~Sinova, T.~Jungwirth, and J.~\v{Z}elezn\'y,
\emph{Efficient electrical spin splitter based on nonrelativistic collinear
antiferromagnetism},
Phys.\ Rev.\ Lett.\ \textbf{126}, 127701 (2021).
\href{https://doi.org/10.1103/PhysRevLett.126.127701}{doi:10.1103/PhysRevLett.126.127701}

\bibitem{ezawa2025bpv}
M.~Ezawa,
\emph{Bulk photovoltaic effects in altermagnets},
Phys.\ Rev.\ B \textbf{111}, L201405 (2025).
\href{https://doi.org/10.1103/PhysRevB.111.L201405}{doi:10.1103/PhysRevB.111.L201405}

\bibitem{ezawa2025pwave}
M.~Ezawa,
\emph{Higher-order bulk photovoltaic effects, quantum geometry, and application
to $p$-wave magnets},
Phys.\ Rev.\ B \textbf{112}, 155308 (2025).
\href{https://doi.org/10.1103/zt2c-v7ly}{doi:10.1103/zt2c-v7ly}

\bibitem{ezawa2026third}
M.~Ezawa,
\emph{Spin-selective elliptic optical dichroism and perfectly spin-polarized
third-order nonlinear photocurrent in altermagnets},
Phys.\ Rev.\ B \textbf{114}, L111201 (2026).
\href{https://doi.org/10.1103/5rrq-5g1k}{doi:10.1103/5rrq-5g1k}

\bibitem{li2026cpd}
D.~Li, T.~Qin, and J.~Zhou,
\emph{Circular phonon dichroism in $d$-wave altermagnets},
Chin.\ Phys.\ Lett.\ \textbf{43}, 110709 (2026).
\href{https://doi.org/10.1080/0256-307X.43.11.110709}{doi:10.1080/0256-307X.43.11.110709}

\bibitem{smejkal2022gmr}
L.~\v{S}mejkal, A.~B.~Hellenes, R.~Gonz\'alez-Hern\'andez, J.~Sinova, and
T.~Jungwirth,
\emph{Giant and tunneling magnetoresistance in unconventional collinear
antiferromagnets with nonrelativistic spin-momentum coupling},
Phys.\ Rev.\ X \textbf{12}, 011028 (2022).
\href{https://doi.org/10.1103/PhysRevX.12.011028}{doi:10.1103/PhysRevX.12.011028}

\bibitem{gonzalezleon2013}
A.~G\'omez-Le\'on and G.~Platero,
\emph{Floquet-Bloch theory and topology in periodically driven lattices},
Phys.\ Rev.\ Lett.\ \textbf{110}, 200403 (2013).
\href{https://doi.org/10.1103/PhysRevLett.110.200403}{doi:10.1103/PhysRevLett.110.200403}

\bibitem{wang2013}
Y.~H.~Wang, H.~Steinberg, P.~Jarillo-Herrero, and N.~Gedik,
\emph{Observation of Floquet-Bloch states on the surface of a topological
insulator},
Science \textbf{342}, 453 (2013).
\href{https://doi.org/10.1126/science.1239834}{doi:10.1126/science.1239834}

\bibitem{rudner2020}
M.~S.~Rudner and N.~H.~Lindner,
\emph{Band structure engineering and non-equilibrium dynamics in Floquet
topological insulators},
Nat.\ Rev.\ Phys.\ \textbf{2}, 229 (2020).
\href{https://doi.org/10.1038/s42254-020-0170-z}{doi:10.1038/s42254-020-0170-z}

\bibitem{oka2009}
T.~Oka and H.~Aoki,
\emph{Photovoltaic Hall effect in graphene},
Phys.\ Rev.\ B \textbf{79}, 081406(R) (2009).
\href{https://doi.org/10.1103/PhysRevB.79.081406}{doi:10.1103/PhysRevB.79.081406}

\bibitem{mciver2020}
J.~W.~McIver, B.~Schulte, F.-U.~Stein, T.~Matsuyama, G.~Jotzu, G.~Meier, and
A.~Cavalleri,
\emph{Light-induced anomalous Hall effect in graphene},
Nat.\ Phys.\ \textbf{16}, 38 (2020).
\href{https://doi.org/10.1038/s41567-019-0698-y}{doi:10.1038/s41567-019-0698-y}

\bibitem{lindner2011}
N.~H.~Lindner, G.~Refael, and V.~Galitski,
\emph{Floquet topological insulator in semiconductor quantum wells},
Nat.\ Phys.\ \textbf{7}, 490 (2011).
\href{https://doi.org/10.1038/nphys1926}{doi:10.1038/nphys1926}

\bibitem{kitagawa2010}
T.~Kitagawa, E.~Berg, M.~Rudner, and E.~Demler,
\emph{Topological characterization of periodically driven quantum systems},
Phys.\ Rev.\ B \textbf{82}, 235114 (2010).
\href{https://doi.org/10.1103/PhysRevB.82.235114}{doi:10.1103/PhysRevB.82.235114}

\bibitem{jotzu2014}
G.~Jotzu, M.~Messer, R.~Desbuquois, M.~Lebrat, T.~Uehlinger, D.~Greif, and
T.~Esslinger,
\emph{Experimental realization of the topological Haldane model with ultracold
fermions},
Nature \textbf{515}, 237 (2014).
\href{https://doi.org/10.1038/nature13915}{doi:10.1038/nature13915}

\bibitem{rudner2013}
M.~S.~Rudner, N.~H.~Lindner, E.~Berg, and M.~Levin,
\emph{Anomalous edge states and the bulk-edge correspondence for periodically
driven two-dimensional systems},
Phys.\ Rev.\ X \textbf{3}, 031005 (2013).
\href{https://doi.org/10.1103/PhysRevX.3.031005}{doi:10.1103/PhysRevX.3.031005}



\bibitem{xie2026floquet}
X.~Xie, Z.~Zhang, B.~Huang, Y.~Dai, and C.~Niu,
\emph{Floquet quantum anomalous Hall states with tunable Chern numbers and
thermal signatures in altermagnets},
Nano Lett.\ (2026).
\href{https://doi.org/10.1021/acs.nanolett.6c04819}{doi:10.1021/acs.nanolett.6c04819}

\bibitem{feng2025typeII}
P.~Feng, C.-Y.~Tan, M.~Gao, X.-W.~Yan, Z.-X.~Liu, P.-J.~Guo, F.~Ma, and
Z.-Y.~Lu,
\emph{Type-II quantum spin Hall insulator without time-reversal symmetry},
Sci.\ China Phys.\ Mech.\ Astron.\ \textbf{69}, 127011 (2026).
\href{https://doi.org/10.1007/s11433-026-3097-y}{doi:10.1007/s11433-026-3097-y}

\bibitem{yang2011qsh}
Y.~Yang, Z.~Xu, L.~Sheng, B.~Wang, D.~Y.~Xing, and D.~N.~Sheng,
\emph{Time-reversal-symmetry-broken quantum spin Hall effect},
Phys.\ Rev.\ Lett.\ \textbf{107}, 066602 (2011).
\href{https://doi.org/10.1103/PhysRevLett.107.066602}{doi:10.1103/PhysRevLett.107.066602}

\bibitem{sheng2006spinchern}
D.~N.~Sheng, Z.~Y.~Weng, L.~Sheng, and F.~D.~M.~Haldane,
\emph{Quantum spin-Hall effect and topologically invariant Chern numbers},
Phys.\ Rev.\ Lett.\ \textbf{97}, 036808 (2006).
\href{https://doi.org/10.1103/PhysRevLett.97.036808}{doi:10.1103/PhysRevLett.97.036808}


\bibitem{sheng2013spinchernreview}
L.~Sheng, H.~C.~Li, Y.~Y.~Yang, D.~N.~Sheng, and D.~Y.~Xing,
\emph{Spin Chern numbers and time-reversal-symmetry-broken quantum spin Hall effect},
Chin.\ Phys.\ B\ \textbf{22}, 067201 (2013).
\href{https://doi.org/10.1080/1674-1056/22/6/067201}{doi:10.1080/1674-1056/22/6/067201}



\bibitem{chen2026qsh}
Z.~Chen, F.~Zhan, Z.~Qin, D.-S.~Ma, D.-H.~Xu, and R.~Wang,
\emph{Quantum spin Hall effect with extended topologically protected features
in altermagnetic multilayers},
Nano Lett.\ \textbf{26}, 4197 (2026).
\href{https://doi.org/10.1021/acs.nanolett.6c00136}{doi:10.1021/acs.nanolett.6c00136}


\bibitem{bukov2015}
M.~Bukov, L.~D'Alessio, and A.~Polkovnikov,
\emph{Universal high-frequency behavior of periodically driven systems: From
dynamical stabilization to Floquet engineering},
Adv.\ Phys.\ \textbf{64}, 139 (2015).
\href{https://doi.org/10.1080/00018732.2015.1055918}{doi:10.1080/00018732.2015.1055918}

\bibitem{blanes2009}
S.~Blanes, F.~Casas, J.~A.~Oteo, and J.~Ros,
\emph{The Magnus expansion and some of its applications},
Phys.\ Rep.\ \textbf{470}, 151 (2009).
\href{https://doi.org/10.1016/j.physrep.2008.11.001}{doi:10.1016/j.physrep.2008.11.001}

\bibitem{mikami2016}
T.~Mikami, S.~Kitamura, K.~Yasuda, N.~Tsuji, T.~Oka, and H.~Aoki,
\emph{Brillouin-Wigner theory for high-frequency expansion in periodically
driven systems: Application to Floquet topological insulators},
Phys.\ Rev.\ B \textbf{93}, 144307 (2016).
\href{https://doi.org/10.1103/PhysRevB.93.144307}{doi:10.1103/PhysRevB.93.144307}


\bibitem{eckardt2017}
A.~Eckardt,
\emph{Colloquium: Atomic quantum gases in periodically driven optical lattices},
Rev.\ Mod.\ Phys.\ \textbf{89}, 011004 (2017).
\href{https://doi.org/10.1103/RevModPhys.89.011004}{doi:10.1103/RevModPhys.89.011004}

\bibitem{abanin2015}
D.~A.~Abanin, W.~De Roeck, and F.~Huveneers,
\emph{Exponentially slow heating in periodically driven many-body systems},
Phys.\ Rev.\ Lett.\ \textbf{115}, 256803 (2015).
\href{https://doi.org/10.1103/PhysRevLett.115.256803}{doi:10.1103/PhysRevLett.115.256803}

\bibitem{gusynin2006}
V.~P.~Gusynin, S.~G.~Sharapov, and J.~P.~Carbotte,
\emph{Unusual universal optical conductance of graphene},
Phys.\ Rev.\ Lett.\ \textbf{96}, 256802 (2006).
\href{https://doi.org/10.1103/PhysRevLett.96.256802}{doi:10.1103/PhysRevLett.96.256802}

\bibitem{sambe1973}
R.~H.~Sambe, \emph{Steady states and quasienergies of a quantum-mechanical
system in an oscillating field}, Phys.\ Rev.\ A \textbf{7}, 2203 (1973).


\end{thebibliography}
\end{document}